# Pushing boundaries: the interaction of longitudinal pulses with coexisting fluid phase interfaces

Sandip Das[1,#], Matthias F. Schneider[2,3], Mark F. Hamilton[4], and Matan Mussel[1,*]

[1] Department of Physics, Faculty of Natural Sciences, University of Haifa, Haifa 3103301, Israel
[2] Department of Physics, Technical University of Dortmund, 44227 Dortmund, Germany
[3] Department of Physics, Boston University, Boston, MA, 02215, USA
[4] Applied Research Laboratories, The University of Texas at Austin, Austin, Texas 78766-9767, USA
[#] Present address: Institute of Earth Sciences, The Hebrew University of Jerusalem, Israel
* Correspondence: mmussel@univ.haifa.ac.il

**Abstract**

Elucidating pulse propagation through heterogeneous fluid media requires understanding the dynamic interaction between longitudinal pulses and fluid phase boundaries. Using numerical simulations of a fluid with a van der Waals phase diagram, we investigate the spatiotemporal dynamics induced by localized, large-amplitude longitudinal pulses launched within coexisting low- and high-density fluid domains. Accounting for the full nonlinear terms, we show that pulses that reversibly cross the phase transition do not survive interaction with a phase boundary. Nevertheless, pulses with sufficiently large amplitudes can push the interface, generate transient unstable domains of the opposite phase, and translate an entire phase domain. These findings demonstrate a contactless mechanism for acoustic momentum transfer across phase interfaces, offering a framework for the pulse-driven manipulation of fluid phase architecture and soft-matter memory systems.

## 1 Introduction

When a longitudinal pulse reaches the interface between two materials, part of the pulse is transmitted into the second medium, while another part is reflected back. Whereas in linear acoustics these phenomena are solely governed by the mismatch in acoustic impedance, nonlinear pulses experience modifications to their amplitude, width, and velocity, or can even split into several distinct waves [1]. The interaction becomes even more complex when the interface is a phase boundary separating two thermodynamic phases of the same medium. In this case, the localized pulse does not merely encounter a passive interface; instead, it interacts dynamically with a thermodynamic entity capable of changing its state.

Such wave-boundary dynamics have been studied in depth in solids, where high-amplitude, localized stress waves serve as powerful tools to probe the real-time kinetics of structural phase transitions. When a rapid longitudinal pulse traverses an unstable crystal lattice—such as a shape memory alloy—the induced mechanical stress drives the nucleation of a moving martensitic phase front [2,3]. A preceding theoretical framework laid the continuum mechanics foundation for tracking how such phase boundaries interact with dynamic waves [4]. Based on conservation laws and constitutive relations, this theory demonstrated that a phase boundary is not a passive wall, but a dynamic interface that fundamentally alters acoustic wave propagation by modulating the material's local elastic and dissipative properties [5].

Phase transformation may also act as an active driver of acoustic pulses, with the direction of the density shift dictating the wave emission mechanism. On one hand, the transition from a high-density to a low-density phase, which is accompanied by volume expansion, can generate a distinct compression pulse as the moving interface displaces the surrounding medium [6]. Conversely, the reverse transition from low-density domains to high-density states releases localized excess energy; simulations demonstrate that this compacting phase change similarly triggers the emission of longitudinal stress waves alongside heat redistribution [7].

The interaction between acoustic waves and phase boundaries is likely to have profound biological relevance. Under physiological conditions, lipid membranes operate remarkably close to a liquid-ordered/liquid-disordered phase coexistence region [8]. It was further demonstrated in nonliving lipid monolayers that such a proximity to a phase transition enables membranes to propagate longitudinal pulses with distinct nonlinear properties that strikingly resemble action potentials, leading to the hypothesis of a fundamental link between the two phenomena [9–11]. However, biological membranes in vivo are presumably crowded and domain-segregated. As a result, these acoustic pulses must continually traverse phase boundaries between distinct lipid domains, motivating the characterization of this interaction in a minimal model.

In previous work, we examined the nonlinear dynamics resulting from the head-on collision of longitudinal pulses that reversibly cross a phase transition, demonstrating how acoustic superposition breaks down near a phase boundary [12]. Extending these concepts to phase-separated media, we set out to study how compression pulses push and manipulate a phase boundary within a coexisting system. Earlier numerical work demonstrated that domain coalescence in a state of phase coexistence spontaneously generates longitudinal waves; however, those self-generated pulses exhibited relatively small amplitudes and appeared to have a negligible effect on the phase boundary [7]. Here, we systematically test the hypothesis that larger-amplitude waves can actively alter the phase interface. By numerically solving a continuum model of a compressible fluid near a phase transition, we demonstrate that high-amplitude pulses can substantially displace the phase boundary. Furthermore, we show that the same initial stimulus generates distinct sound pulse profiles depending on whether it acts on the high-density or low-density phase, leading to a quantitatively different movement of the phase boundary. Lastly, we reveal that high-amplitude pulses can translate an entire phase domain, a phenomenon that opens exciting possibilities for engineering applications such as acoustically driven information storage in phase-coexisting media.

## 2 Model Description

Phase transitions in the single-component system are captured via the van der Waals (vdW) fluid model [13] , which describes the coupled dynamics of five fields of the medium: density ($\rho$), velocity ($v$), pressure ($p$), specific energy ($E$), and temperature ($\theta$). The density gradient links Korteweg’s capillarity with the stress-tensor chemical potential [14], yielding smooth, diffuse phase interfaces of finite thickness. This diffuse-boundary approach eliminates moving boundary conditions, making it particularly well-suited for problems involving substantial interface deformation [15].

In the Eulerian frame of reference [16], the governing equations of the vdW fluid model consist of three conservation laws (mass, momentum, and energy). Using tildes ($\widetilde{\ \ }$) to designate dimensionless variables and parameters, the conservation laws are, respectively:

$$\partial_{\tilde{t}}\tilde{\rho} + \widetilde{\nabla} \cdot \left(\tilde{\rho}\vec{\tilde{v}}\right) = 0, \tag{1}$$

$$\tilde{\rho}\left(\partial_{\tilde{t}} + \vec{\tilde{v}} \cdot \widetilde{\nabla}\right)\vec{\tilde{v}} = -\widetilde{\nabla}p + \tilde{\mu}\left[\widetilde{\nabla}^2\vec{\tilde{v}} + \frac{1}{3}\widetilde{\nabla}\left(\widetilde{\nabla} \cdot \vec{\tilde{v}}\right)\right] + \widetilde{K}\tilde{\rho}\widetilde{\nabla}\left(\widetilde{\nabla}^2\tilde{\rho}\right), \tag{2}$$

$$
\begin{aligned}
\tilde{\rho}\left(\partial_{\tilde{t}} + \vec{\tilde{v}} \cdot \widetilde{\nabla}\right)\tilde{E} = {} & \tilde{k}\widetilde{\nabla}^2\tilde{\theta} - \widetilde{\nabla} \cdot \left(\tilde{p}\tilde{\vec{v}}\right) + \widetilde{\nabla} \cdot \left( \tilde{\mu}\left[\frac{1}{2}\widetilde{\nabla}\left(\vec{\tilde{v}}\right)^2 + \left(\vec{\tilde{v}} \cdot \widetilde{\nabla}\right)\tilde{\vec{v}} - \frac{2}{3}\left(\nabla \cdot \vec{\tilde{v}}\right)\vec{\tilde{v}}\right] \right) \\
& + \widetilde{K}\left\{\tilde{\rho}\left(\vec{\tilde{v}} \cdot \widetilde{\nabla}\right)\widetilde{\nabla}^2\tilde{\rho} - \left(\widetilde{\nabla}\tilde{\rho} \cdot \widetilde{\nabla}\right)\left[\widetilde{\nabla} \cdot \left(\tilde{\rho}\vec{\tilde{v}}\right)\right] + \frac{1}{2}\widetilde{\nabla} \cdot \left[\vec{\tilde{v}}\left(\widetilde{\nabla}\tilde{\rho}\right)^2\right]\right\}.
\end{aligned} \tag{3}
$$

Additionally, the two vdW constitutive equations are:

$$
\tilde{p} = \frac{8\tilde{\theta}\tilde{\rho}}{3-\tilde{\rho}} - 3\tilde{\rho}^2, \tag{4}
$$

$$
\tilde{E} = \tilde{c}_v\tilde{\theta} - 3\tilde{\rho} + \frac{\tilde{v}^2}{2} + \frac{\widetilde{K}}{2}(\nabla\tilde{\rho})^2. \tag{5}
$$

The non-dimensionalization procedure and parameter definitions are detailed in Supplementary Section S1. Specifically, the system is governed by four dimensionless parameters: viscosity ($\tilde{\mu}$), heat capacity ($\tilde{c}_v$), thermal conductivity ($\tilde{k}$), and Korteweg’s capillarity ($K$). Additionally, the dimensionless spatial and temporal coordinates are defined as:

$$
\tilde{x} = \frac{x}{L}\ , \quad \tilde{y} = \frac{y}{L}\ , \quad \tilde{t} = \frac{t}{T}\ , \tag{6}
$$

where the characteristic scales $L$ and $T$ are expressed in terms of the critical point of the phase transition, $(\rho_c, p_c, \theta_c)$, and the fluid viscosity, $\mu$:

$$
L = \frac{\mu}{\sqrt{\rho_c p_c}}\ ; \quad T = \frac{\mu}{p_c}\ ; \quad U = \frac{L}{T} = \sqrt{\frac{p_c}{\rho_c}}. \tag{7}
$$

To capture the dynamics of longitudinal pulses in lipid membranes, we adopt the dimensionless parameter set $\tilde{\mu} = 10^{-2}$, $\tilde{c}_v = 6 \cdot 10^2$, $\tilde{k} = 10^2$, and $\widetilde{K} = 10^{-3}$. These effective, order-of-magnitude values [17] represent a lipid monolayer near its phase transition, a system that allows a direct experimental test, since longitudinal pulses can be excited and detected in it [10]. Alternative fluids, such as water or oxygen near their respective gas-liquid transitions, require different characteristic scales and parameter values, and is beyond the scope of the present work. However, the phase-separation dynamics of this model were previously shown to be qualitatively robust to variations of these parameters [7].

In applying the model to lipid systems, the two-dimensional vdW fluid represents the membrane (or monolayer) plane itself: $\tilde{\rho}$ corresponds to the lipid area density, $\tilde{p}$ to the lateral pressure, and $\tilde{\mu}$ to the in-plane (surface) viscosity. The equation of state therefore defines the nonlinear surface compressibility (dilatational elasticity) of the layer, which softens strongly near the transition, and the Korteweg term sets the line tension of the boundaries between coexisting in-plane domains. The model does not include hydrodynamic coupling to the surrounding aqueous medium, out-of-plane (bending) deformations, or viscoelastic relaxation of the surface moduli [11,18]. Our results should therefore be regarded as a qualitative description of in-plane pulse-boundary interactions in quasi-two-dimensional media near a first-order transition, of which lipid monolayers are a natural experimental realization, rather than a quantitative model of biological membranes.

To initiate the system at a stable coexistence state, we begin the simulation from an unstable state, $\left(\tilde{\rho}_0, \tilde{\theta}_0\right) = (1,0.93)$, with a slight perturbation in the velocity field:

$$
\tilde{v}_0(\tilde{x}, \tilde{y}) = 0.1e^{-4096\left[(\tilde{x}+1.48)^2+(\tilde{y}+1.48)^2\right]} \tag{8}
$$

This drives the system through spinodal decomposition, forming two coexisting domains that coalesce over an extended period until reaching equilibrium [7]. Eventually, the system attains a stable, phase-separated configuration with the velocity field decaying to zero. In this work, the system evolved until $\tilde{t} = 251$ to ensure equilibrium, and the resulting stable solution served as the initial state for introducing localized stimuli.

To initiate a longitudinal pulse, a localized stimulus is generated by transiently applying a stress field with a maximum amplitude $I_{ext}$ and a gaussian spatial profile of width $\lambda = 0.0625$ over the time interval $0 \leq \tilde{t} \leq t_0 = 0.001$:

$$I_{ext}\Theta(\tilde{t})\Theta(t_0 - \tilde{t})e^{-\frac{(\tilde{x}-\tilde{x}_0)^2+(\tilde{y}-\tilde{y}_0)^2}{2\lambda^2}} \quad (9)$$

Here $\Theta$ denotes the Heaviside step function and $(\tilde{x}_0, \tilde{y}_0)$ is the center of the localized perturbation. Term 9 is added into the right-hand side of Eq. 4.

The simulations were performed using the Dedalus spectral framework [19] on a two-dimensional square domain, $-1.5 \leq x/L, y/L \leq 1.5$, with periodic boundary conditions in both directions. Space was discretized with a Fourier pseudospectral method on $256 \times 256$ grid points ($\Delta x = \Delta y = 3/256 \approx 0.0117$) with $3/2$ dealiasing. This spacing resolves the phase boundary (diffuse interface), which spans approximately 30 grid points ($\approx 0.35L$). Time integration used the SBDF2 scheme of Dedalus with a constant time step $\Delta t = 2 \cdot 10^{-5}$. Only the time-derivative terms were treated implicitly. All other terms, including advection, pressure, viscous, heat-conduction and Korteweg capillary terms, were evaluated explicitly.

The deformation of the phase boundary resulting from its interaction with the pulse is reflected in its curvature. This deformation was quantified by identifying the interface in each snapshot and calculating the signed curvature along the contours. Specifically, for each snapshot, we applied the *Canny Edge Detection* algorithm to automatically identify the high-density region and extract its boundaries as closed contours. Subsequently, the signed curvature $c$ was calculated at each point along a contour using its arc-length formulation based on the local deviation in contour direction:

$$c = \frac{dx}{ds}\frac{d^2y}{ds^2} - \frac{dy}{ds}\frac{d^2x}{ds^2} \quad (10)$$

Because the interface is a 1D curve embedded in two dimensions, it possesses a single principal curvature, making the mean curvature identical to $c$. Consequently, we hereafter use the term mean curvature. A nearly straight interface yields low curvature, whereas a sharply curved interface yields high curvature. Lastly, the average value across all contour points was calculated and recorded for each time step.

## 3 Results

Starting from a stable phase-separated state at time $t = 0$, we introduced a localized stimulus into either the low-density or high-density phase to investigate its interaction with the phase boundary within a phase-coexistence regime. Following a sufficiently strong compressive stimulus ($I_{ext} = 150$), a large-amplitude longitudinal pulse was generated. When applied in the low-density domain, the pulse induced a substantial density increase, driving a reversible local phase transition to the high-density state and back (Fig. 1a-d) [17]. Conversely, when applied in the high-density domain, the initial compression increased local density, but the primary impact stemmed from the subsequent rarefaction phase, which temporarily dropped the density from high to low (Fig. 2a-d). Notably, in both configurations the stimulus is identical ($I_{ext}, \lambda, t_0$) and is applied at the same distance from the phase boundary. The two cases therefore differ only in the medium through which the pulse propagates and in the curvature of the interface it encounters (convex when approached from outside, concave when approached from inside). Two central observations across all numerical experiments in this work are that these large-amplitude longitudinal pulses (1) do not survive the encounter with the phase boundary as coherent pulses:

no large-amplitude pulse is transmitted or reflected, and only weak, small-amplitude waves are emitted into both phases, and (2) cause pronounced deformation of the phase boundary.

When initiated in the low-density domain, the stimulus generated an expanding, high-density circular wavefront that propagated outward and collided with the phase boundary, causing substantial interfacial deformation (Fig. 1 and Movie S1). Although the collision generated secondary small-amplitude acoustic waves, the primary large-amplitude pulse annihilated upon reaching the phase boundary. For comparison, along directions that do not intersect the domain the same pulse continues to propagate as a coherent large-amplitude pulse, as also observed in a homogeneous medium [12,17]. Its disappearance is therefore caused by the interface rather than by ordinary propagation losses. Similarly, we do not observe the transmission of a large amplitude pulse when the same stimulus is applied to the high-density domain (Fig. 2 and Movie S2). However, the stimulus created a transient low-density domain whose boundaries expanded more slowly than the accompanying low-amplitude longitudinal acoustic (Fig. 2b-g). This newly formed domain proved unstable, ultimately collapsing back into the surrounding high-density phase (Fig. 2h).

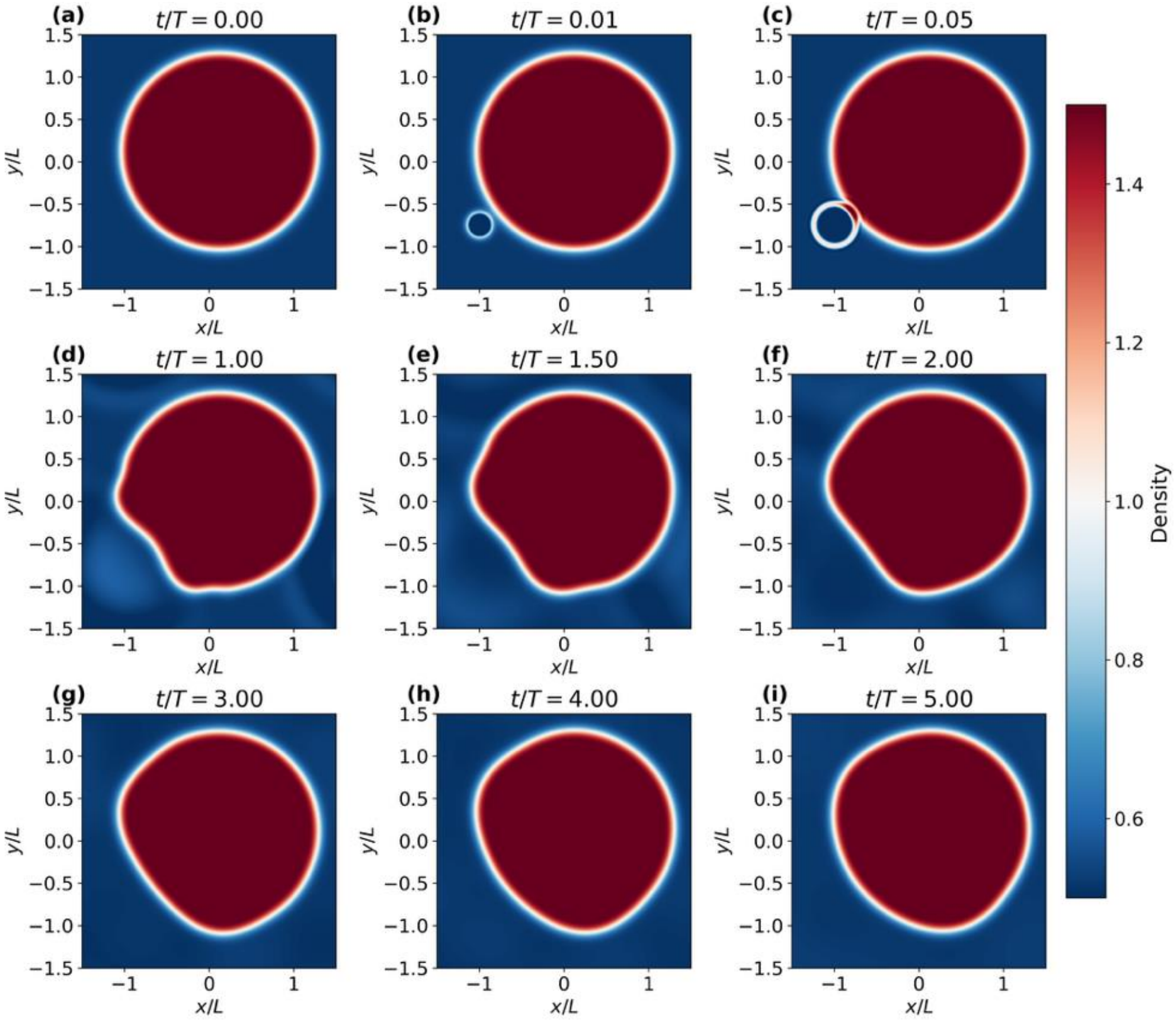

**Figure 1:** Snapshots illustrate time evolution following a localized perturbation initiated at $t = 0$ in a stable, phase-separated system. Stimulus was applied at the low-density domain (coordinates $(x/L, y/L) = (-1, -0.75)$ using $I_{ext} = 150$. For typical lipids, the characteristic timescale $T$ and length scale $L$ (Eq. 7) are on the order of $10$ ms and $1$ mm, respectively [17].

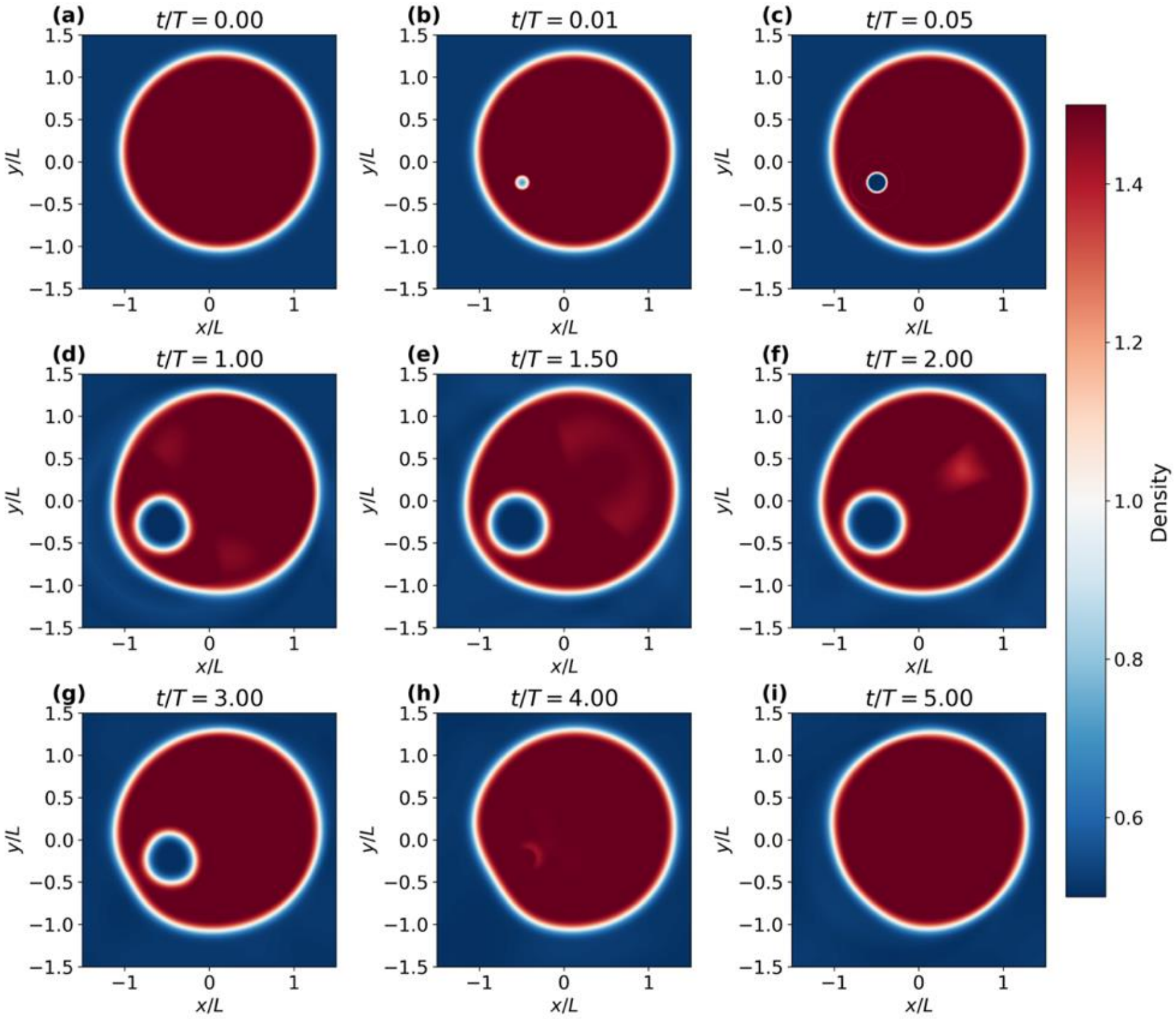

**Figure 2:** Snapshots following a localized perturbation initiated at $t = 0$ in a stable, phase-separated system. Stimulus was applied at the high-density domain (coordinates $(x/L, y/L) = (-0.5, -0.25)$ using $I_{ext} = 150$.

To characterize the thermodynamic state of this transient domain, we followed the local state near the nucleation point in the $p$-$\rho$, $\theta$-$\rho$, and $p$-$\theta$ planes (Fig. S1). The rarefaction phase of the pulse lowers the pressure below the saturation value, driving the local state almost isothermally across the liquid spinodal, through the unstable region, and into the low-density phase. Along the isotherm, the density decreases until the state reaches the low-density branch at roughly the same pressure as the initial high-density state. Since the low-density domain is small and curved, surface tension prevents it from persisting at this pressure, and it collapses. The local state then returns to its initial position on the coexistence curve. The transient domain is thus a genuine low-density phase domain whose short lifetime is set by curvature and by the recovery of the surrounding pressure.

The dynamic evolution of the system is illustrated in Figs. 1 and 2 up to $\frac{t}{T} = 5$, capturing the dominant pulse-boundary collisions and interface deformations. Beyond this initial regime, the system relaxes slowly toward equilibrium without significant structural changes ($\frac{t}{T} > 5$). To resolve the temporal evolution of these two-dimensional dynamics in detail, we generated kymographs by extracting 1D spatial profiles along a diagonal slice across consecutive frames from Movies S1 and S2 (Fig. 3a). Plotted over an extended window of $\frac{t}{T} \in [0, 30]$, these spatiotemporal maps convert the dynamic video sequences into single images of 1D space versus time, providing a precise quantitative picture of wavefront propagation and boundary behavior. The primary distinction between low-density stimulation (Fig. 3b) and high-density stimulation (Fig. 3c) is the nucleation of a transient low-density domain within the bulk high-density phase. Furthermore, the kymograph in Fig. 3c reveals decaying phase-boundary oscillations accompanied by small-amplitude longitudinal pulses that propagate through the high-density medium. We return to this observation in the Discussion section.

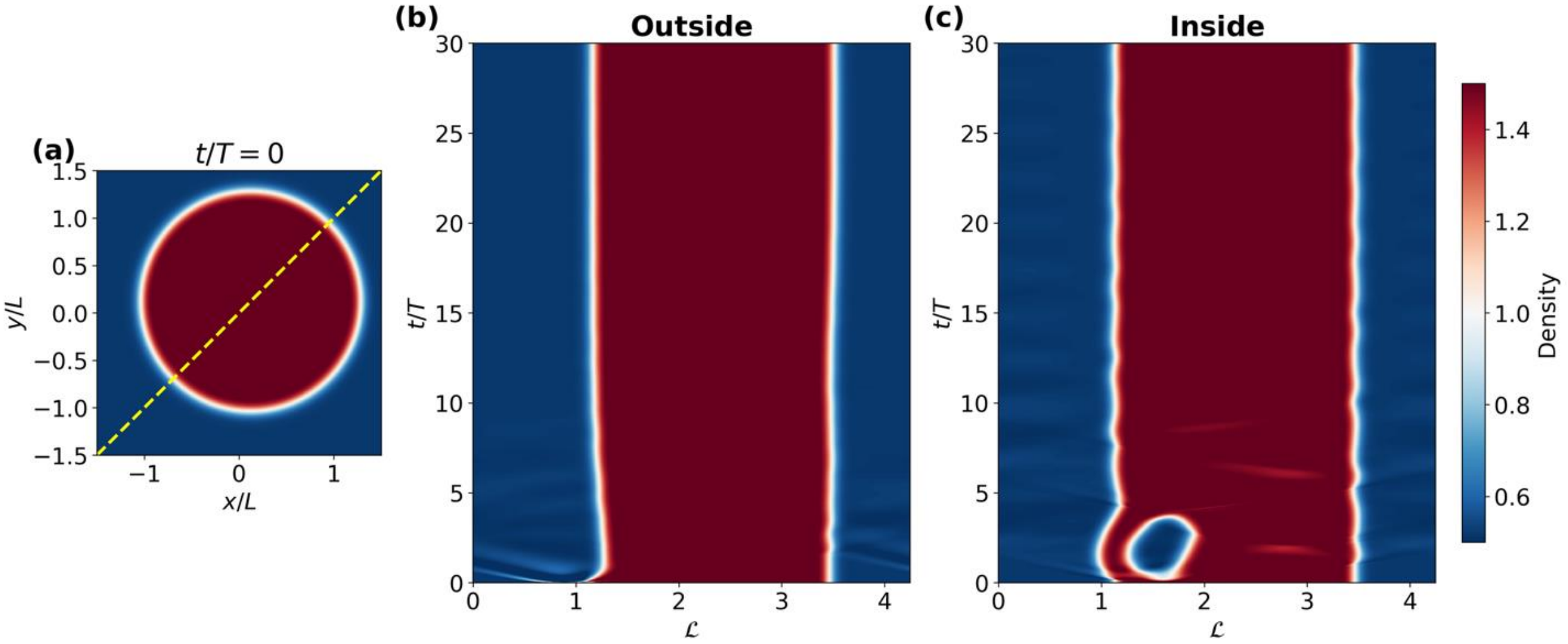

**Figure 3:** (a) A 2D Movie is converted into a single 2D plot (kymograph) showing how the intensity along the diagonal cross-section (yellow line, $\mathcal{L}$) changes over time. (b) Kymograph for stimulus at the low-density domain (Movie S1). (c) Kymograph for stimulus at the high-density domain (Movie S2).

To examine how stimulus strength affects the dynamics of the coexisting phase interfaces, we evaluated a range of stimulus amplitudes. Figures 4 and 5 show the system's response at a representative time for three distinct stimulus amplitudes ($I_{ext} = 25, 100,$ and $200$), corresponding to stimulation within the low-density and high-density domains, respectively. At the lowest stimulus amplitude ($I_{ext} = 25$), the longitudinal pulse produces negligible deformation in both configurations (Figs. 4a and 5a). As the stimulus amplitude increases, however, the magnitude of the interface deformation progressively grows (Figs. 4b,c and 5b,c).

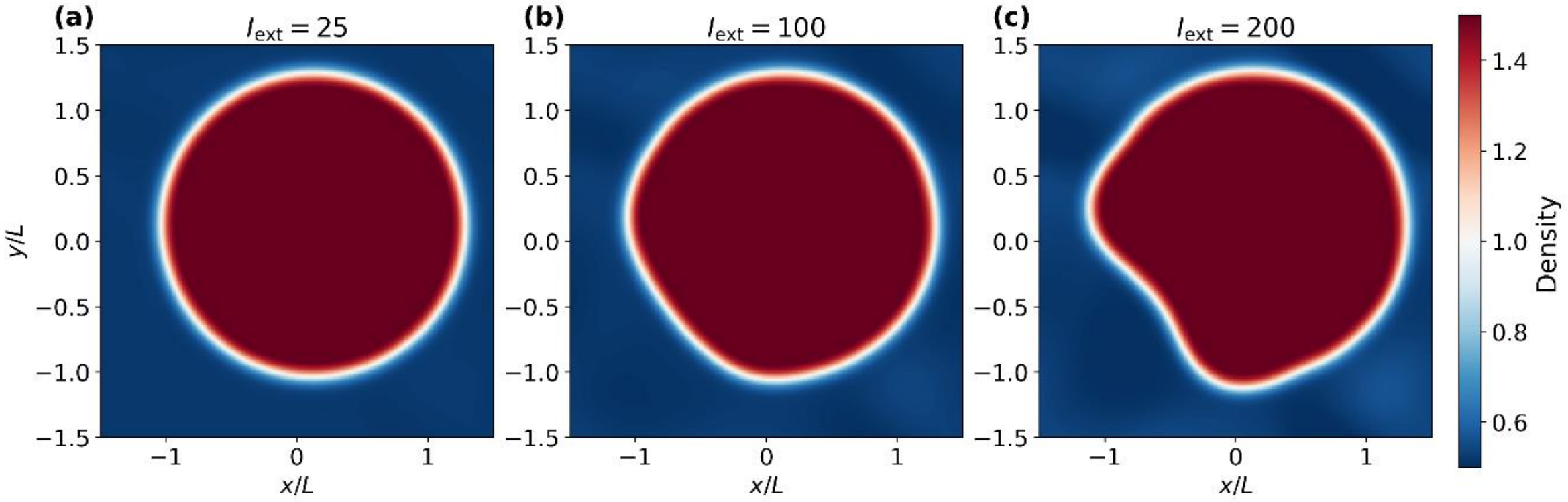

**Figure. 4:** Snapshots of the coexisting phase boundary at a representative time ($\frac{t}{T} = 2$) following stimulation within the low-density phase [applied at $(x, y) = (-1.0, -0.75)$] across three distinct stimulus strengths: (a) $I_{ext} = 25$, showing wave propagation with negligible interface deformation; (b) $I_{ext} = 100$, illustrating moderate boundary indentation; and (c) $I_{ext} = 200$, demonstrating substantial deformation of the phase boundary upon pulse arrival.

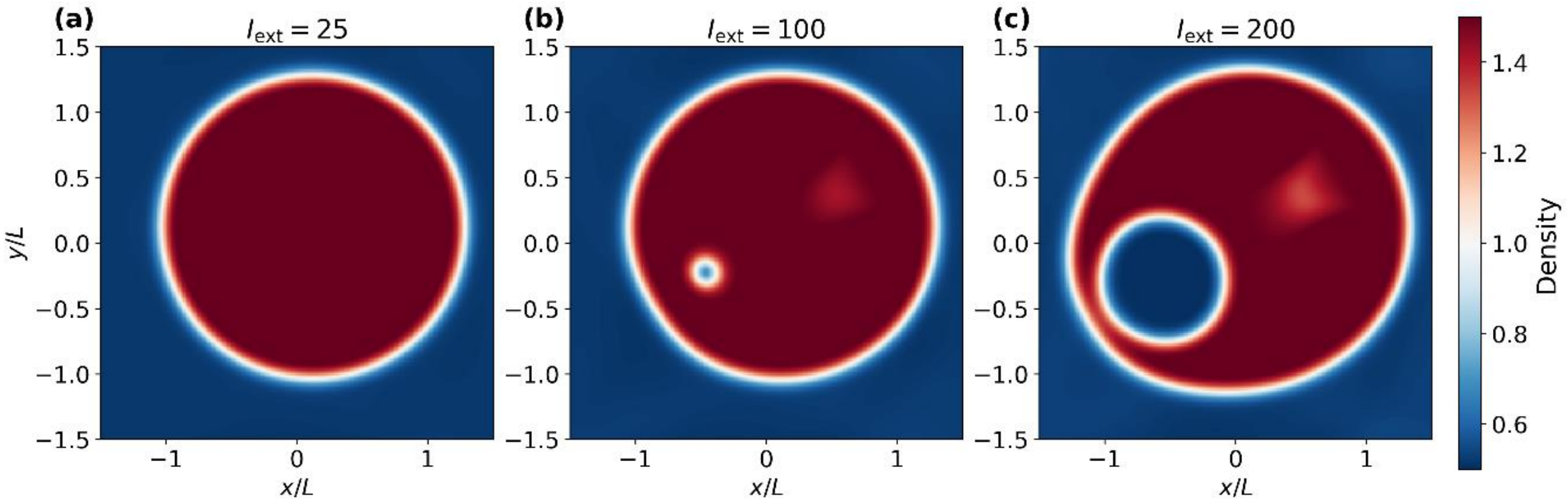

**Figure 5:** Snapshots of the coexisting phase boundary at the same representative time ($\frac{t}{T} = 2$) following stimulation within the high-density phase [applied at $(x, y) = (-0.5, -0.25)$] across three distinct stimulus strengths: (a) $I_{ext} = 25$, producing minimal boundary distortion; (b) $I_{ext} = 100$, showing the formation of a transient low-density domain and accompanying interface deformation; and (c) $I_{ext} = 200$, displaying pronounced boundary deformation and an expanded transient rarefaction region.

To quantitatively analyze boundary deformation, we tracked the frame-averaged mean curvature of the interface over time, as plotted in Figs. 6a and 6b for Movies S1 and S2, respectively. For stimulation within the low-density phase (Fig. 6a), the interface deformation manifests as a pronounced increase in mean curvature over the interval $\frac{t}{T} \in [0, 5]$, directly mirroring the spatial deformation observed in Fig. 1. Conversely, the nucleation of a transient low-density domain within the bulk high-density phase produces a rapid decrease in average mean curvature (Fig. 6b). Interestingly, as this transient domain expands in area ($\frac{t}{T} \in [0, 4]$), its net contribution to the spatially averaged mean curvature changes only marginally. Once the domain undergoes topological collapse at $\frac{t}{T} \approx 4$, a steep increase in average mean curvature is observed.

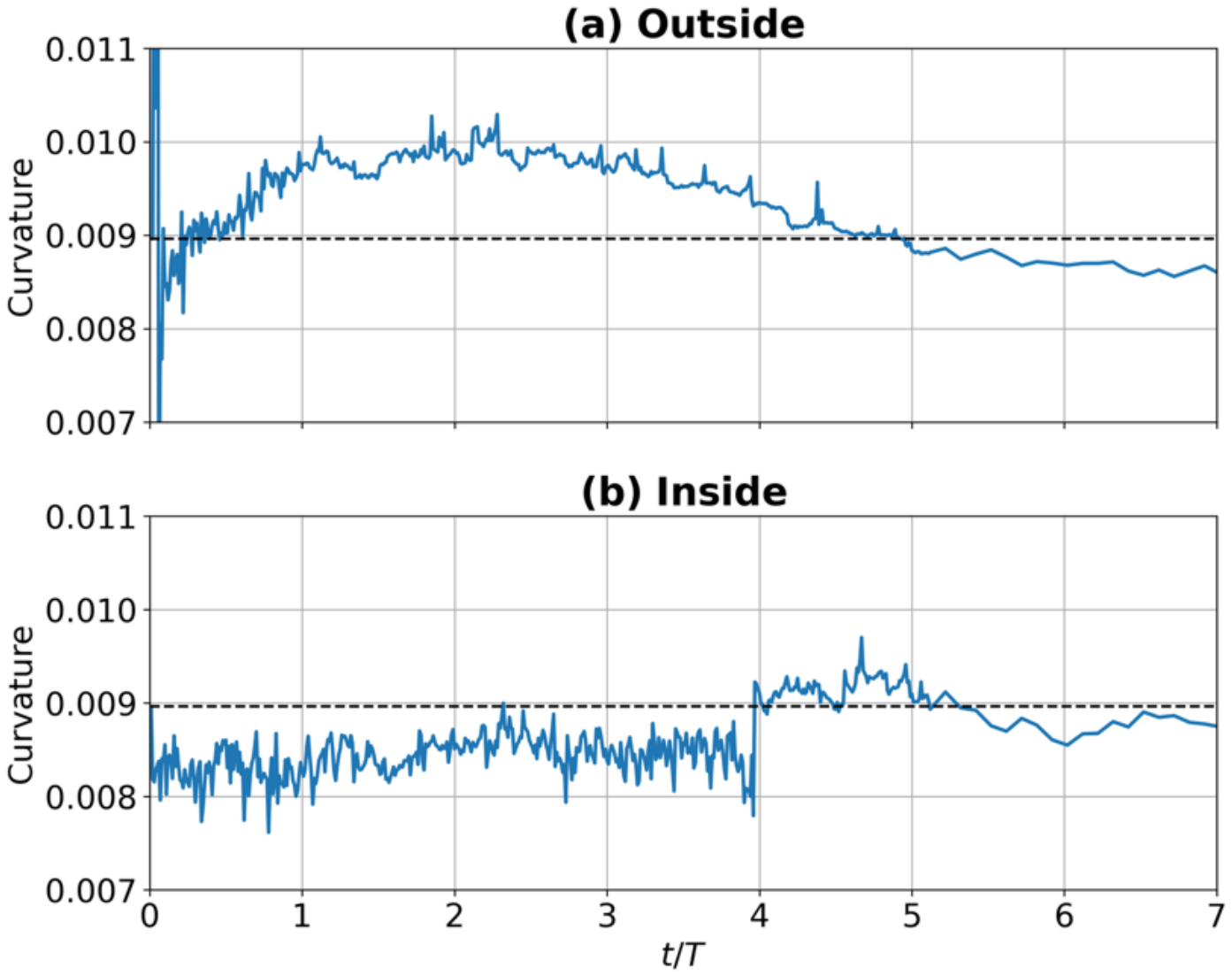

Figure 6: Frame-averaged mean curvature of the interface over time for (a) low-density stimulation (Movie S1) and (b) high-density stimulation (Movie S2). Dashed black line marks the averaged mean curvature at $t = 0$.

To summarize the overall morphological response, we evaluated the temporal mean of the spatially averaged curvature over the window $0 \leq \frac{t}{T} \leq 5$, yielding a single metric for each excitation amplitude. Figure 7 plots this time-averaged mean curvature as a function of stimulus strength ($I_{ext}$). For both low-density and high-density stimulation, small amplitudes ($I_{ext} < 25$) produce only a very small shift in curvature, confirming that weak acoustic pulses induce negligible boundary deformation. At higher amplitudes, the two curves show opposite trends, consistent with the transient behavior observed in Figure 6. Specifically, stimulating the low-density domain results in a monotonic increase in the time-averaged mean curvature (solid light-blue curve), whereas stimulating the high-density domain exhibits a decrease (dotted-dashed blue curve).

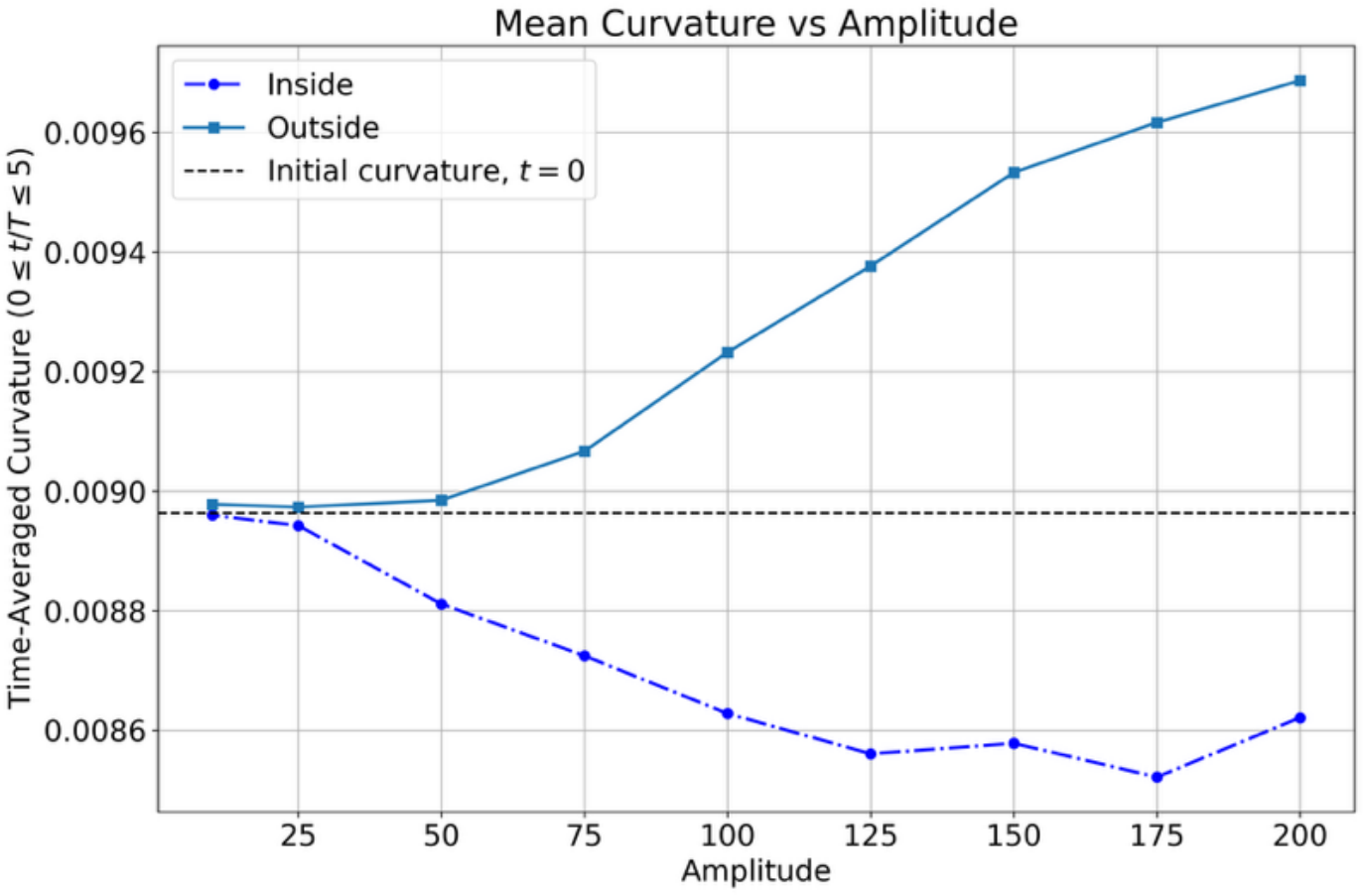

Figure 7: Time-averaged mean curvature over $0 \leq \frac{t}{T} \leq 5$ versus stimulus amplitude ($I_{ext}$). Sub-threshold perturbations ($I_{ext} < 25$) induce minimal deformation, while larger amplitudes drive opposing monotonic trends for low-density (solid light-blue) and high-density (dotted-dashed blue) stimulation regimes.

Beyond transient boundary deformations, the collision of a longitudinal pulse with the phase boundary displaces the domain as a whole. Once the deformations relax, the domain returns to a circular equilibrium shape, but a comparison of the initial and final states reveals a net lateral displacement. Because a phase domain is not a permanently identifiable material body, this displacement may involve local phase conversion at the boundary as well as material transport, as discussed further in the Discussion section. Figures 8 and 9 display subtraction images between the final relaxed state ($\frac{t}{T} = 50$) and the initial state ($\frac{t}{T} = 0$) across three stimulus amplitudes ($I_{ext} = 25, 100$, and $200$) for low-density and high-density stimulation, respectively. In both configurations, the degree of domain translation scales directly with stimulus strength.

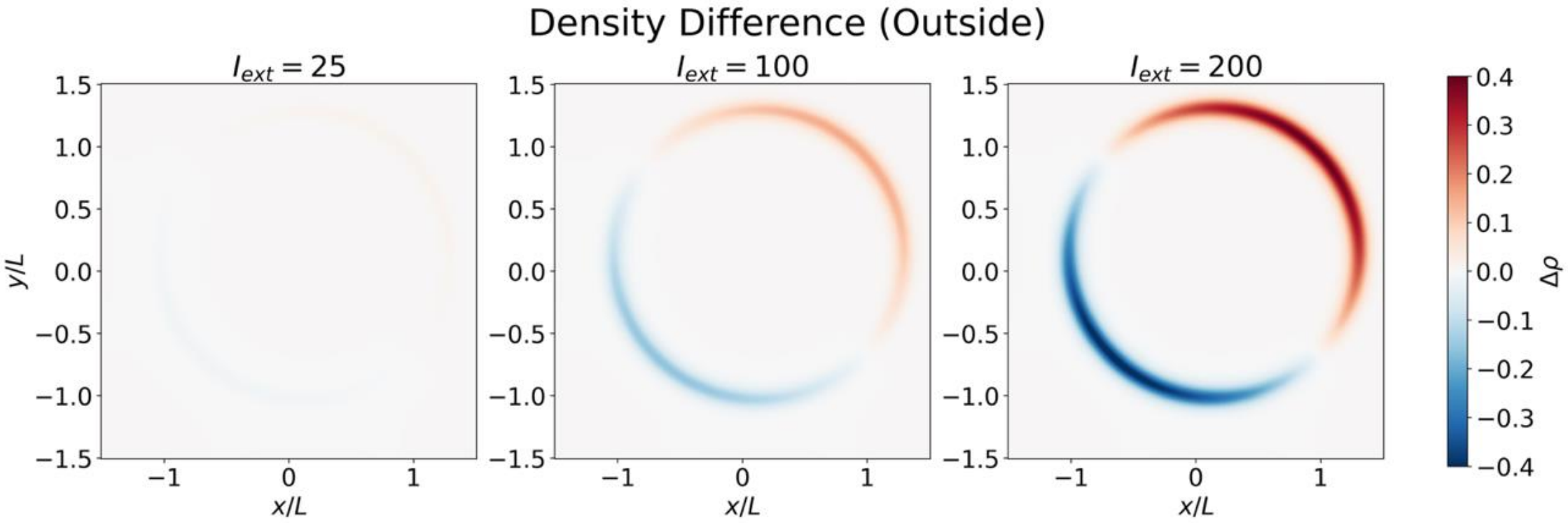

Figure 8: Spatial subtraction images (final ($\frac{t}{T} = 50$) minus initial ($\frac{t}{T} = 0$) equilibrium state) showing net domain translation following external pulse impact across three stimulus amplitudes ($I_{ext} = 25, 100$, and $200$). Stimulus was applied in the low-density domain at $(x, y) = (-1, -0.75)$. Color intensity indicates the magnitude of spatial shift.

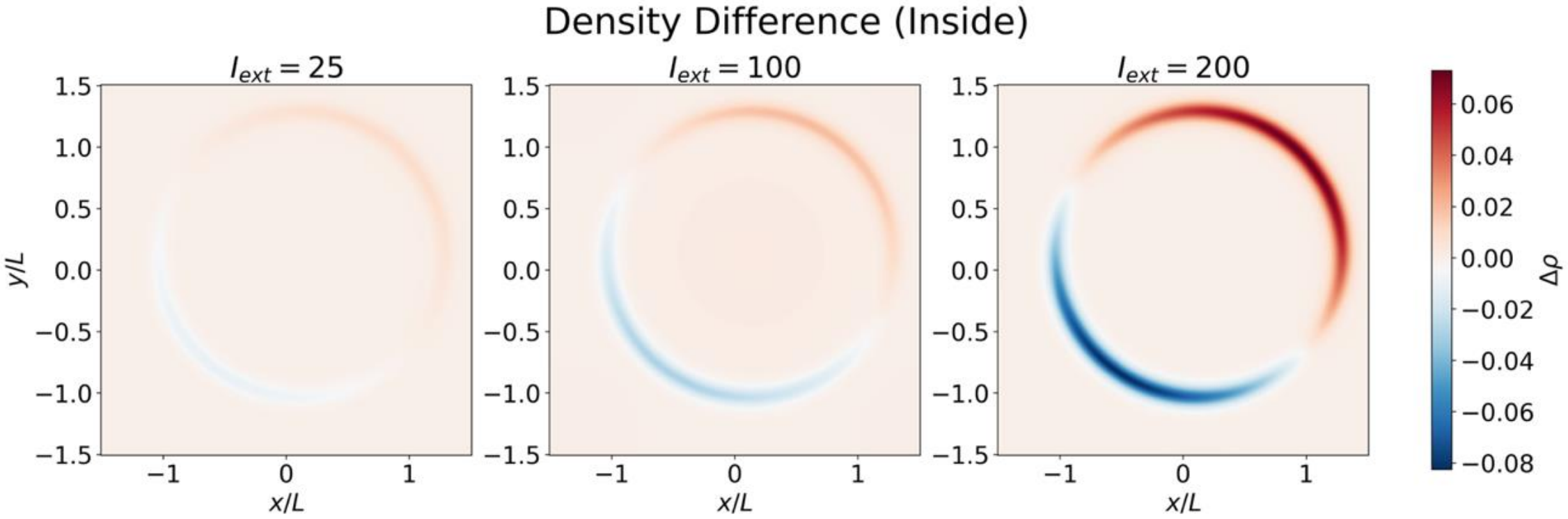

Figure 9: Spatial subtraction images showing net domain translation following internal pulse impact across three stimulus amplitudes ($I_{ext} = 25, 100$, and $200$), yielding a smaller displacement than external stimulation (note scale bar). Stimulus was applied at $(x, y) = (-0.5, -0.25)$.

Crucially, for an identical stimulus at the same distance from the boundary, stimulation outside the domain (Fig. 8) induces a substantially larger net displacement than stimulation inside (Fig. 9). This difference reflects both the different pulses generated in the two media and the interface geometry: an external pulse pushes the convex interface from one side, whereas an internal pulse eventually loads the surrounding concave interface from all directions, so that much of the imparted momentum cancels. To further highlight this spatial shift, diagonal cross-sectional profiles showing the domain displacement for each scenario in Figs. 8 and 9 are provided in Fig. S2 (Supplementary Material section S2).

## 4 Discussion

In this work, we numerically investigated the nonlinear hydrodynamic response of a fluid near a phase transition, focusing on the dynamic interaction between longitudinal density pulses and a phase boundary in a coexisting phase system. We showed that while low-amplitude longitudinal pulses do not significantly alter the spatial phase configuration, high-amplitude pulses exert sufficient pressure to displace the boundary and even push an entire phase domain.

Large-amplitude pulses do not survive as coherent structures after reaching the phase boundary, which raises the question of where their energy goes. Because the pulse transiently carries the medium across the phase transition, its high-density region becomes indistinguishable from the high-density domain upon contact, so it cannot persist as a distinct propagating structure. The stiffer high-density phase, in turn, supports only small-amplitude, sub-transition disturbances. We therefore suggest that the pulse energy is redistributed into (i) mechanical work displacing the interface and, eventually, translating the domain, (ii) capillary energy stored in the deformed interface and later released, (iii) weak acoustic waves radiated into both phases, and (iv) viscous dissipation into heat. This picture is consistent with our earlier finding that in a vdW fluid, local phase transitions, such as the collapse of a low-density domain into the high-density state, release excess energy partly as propagating longitudinal waves and partly as heat [7].

The system exhibits a pronounced asymmetry depending on the domain of stimulation. A stimulus applied within the high-density phase triggers the transient appearance of a low-density domain, which then relaxes back toward equilibrium, whereas the inverse phenomenon is absent when the same type of stimulus is applied in the low-density domain. These transient dynamics raise intriguing questions for non-equilibrium control: can targeted acoustic pulses be engineered to stabilize an otherwise unstable domain, or even trigger the de novo creation of a new phase domain from an initially homogeneous background?

The collapse of such a transient low-density domain is followed by pronounced boundary oscillations (Fig. 2b). Following the same energy argument, the waves released by the collapse [7] repeatedly reflect from the domain boundaries, setting up localized reverberations that appear over time as decaying boundary oscillations. While a complete characterization lies beyond the scope of this work, these oscillations suggest a rich interplay between energy dissipation and acoustic reverberation that warrants dedicated study.

When an acoustic pulse is applied to the fluid, a domain can appear to translate in space (Figs. 8, 9). This apparent motion likely arises from actual mass transport via advection (momentum transfer), as can be seen from subsequent time points (Movies S1, S2 and Figs. 1, 2). However, because a phase domain is not a permanently identifiable material body, some of the apparent movement may result from local phase conversion—where the high-density phase evaporates on one side and condenses on the other—creating the illusion of a moving object. This latter effect is demonstrated in an exaggerated way in Movie S3, which shows two high-density domains in a metastable state of coexistence after an acoustic pulse has already collided with them and they have relaxed back to a spherical shape. Specifically, we observe evaporation of the smaller domain accompanied by condensation onto the larger domain. The velocity field is shown alongside. Quantifying the relative contributions of advection versus local phase conversion is left for future work.

The results presented here were obtained for a single parameter set and a single geometry, and their generality deserves comment. Two timescales govern the interaction: the pulse-interface contact time, $\tau_p \sim \ell_p/c$ (the pulse width over the sound speed) and the viscocapillary relaxation time of the interface, $\tau_{int} \sim \mu R/\sigma$, where $R$ is the domain radius and $\sigma \propto \sqrt{\widetilde{K}}$ is the line tension. In our simulations $\tau_p < \tau_{int}$ (deformation develops over $t/T \approx 0$-$1$ and relaxes over $t/T \gtrsim 5$), so the collision acts approximately as an impulse. On this basis, we expect a higher viscosity to raise the threshold amplitude and reduce deformation and displacement by attenuating the pulse before impact, and a larger capillarity to resist deformation, accelerate shape recovery and raise the nucleation barrier for transient domains, while affecting the net translation less. Geometrically, the domain radius here is large compared with the stimulus width ($R/\lambda \approx 17$), so the deformation is localized, and curvature effects (Laplace pressure $\propto \sigma/R$) are weak. For a given pulse, we expect the net displacement to decrease with domain size, since the domain mass scales as $R^2$ in two dimensions. When $R$ becomes comparable to $\lambda$, the pulse should instead act on the domain as a whole, with a larger relative displacement and an increasing role for curvature; the collapse of the small transient domains in Fig. 2 is consistent with this. A systematic exploration of the dependence on $\tilde{\mu}, \tilde{K}$ and $R/\lambda$ requires a dedicated simulation campaign and is left for future work.

The net domain displacement can be rationalized by a simple impulse argument. Because the pulse-interface interaction is short compared with the relaxation of the domain, the domain receives a net momentum $p_d$ and is subsequently decelerated by viscous drag, giving a displacement $\Delta \approx p_d \tau_d / M$, where $\tau_d$ is the viscous damping time and $M \propto \rho R^2$ is the domain mass. Since the stimulus injects no net momentum, $p_d$ arises solely from geometric asymmetry. An external source loads only the part of the convex interface that subtends its expanding wavefront, yielding a net impulse directed away from the source. An internal source loads the surrounding concave interface from all directions, so that the contributions largely cancel and only a small residual, set by the offset of the source from the domain center, remains. This explains why, for an identical stimulus at the same distance from the boundary, external stimulation produces a much larger displacement (Figs. 8, 9). The argument further predicts that $\Delta$ grows monotonically with stimulus amplitude, consistent with Fig. S2, that it decreases with domain size, and that it depends on viscosity through $\tau_d$ but only weakly on capillarity, which governs shape recovery rather than the momentum budget. A quantitative test of these scalings is left for future work.

We emphasize that the present study is two-dimensional. This choice is motivated by our focus on quasi-two-dimensional media such as lipid monolayers and membranes, but three-dimensional systems may behave quantitatively and even qualitatively differently. In 3D, phase boundaries are surfaces with two principal curvatures, so capillarity can itself destabilize thin necks (the Rayleigh-Plateau instability, which has no counterpart for a line interface in 2D), and a richer set of topologies (e.g., toroidal domains) becomes available. In addition, pulses spread spherically and therefore decay faster with distance, and the delivered momentum is distributed over a domain mass that scales as $R^3$ rather than $R^2$.

Among lipid systems, monolayers spread at the air-water interface come closest to compressible, single-component two-dimensional fluids with diffuse interfaces near a first-order phase transition. They are also known to support in-plane longitudinal pulses [10,11]. Although the model has previously reproduced several nonlinear in-plane phenomena near the phase transition at a qualitative level [17], a quantitative comparison with membrane experiments would require extending it to include momentum exchange with the water subphase, membrane bending, and frequency-dependent surface moduli.

Momentum conservation in biological interfaces is very poorly studied, even though cells are $\approx 80\%$ interfacial water representing a folded and wrapped up interface of $\approx 1mm$ length. Pulse propagation along such interfaces has been proposed as a clever mechanism for communication between and within cells [20,21]. Because cell membranes are heterogeneous, with “soft” and “hard” domains, our study takes a first glance into this exciting new application of physics in biology. Experimentally, lipid monolayers at the air-water interface offer a direct test: longitudinal pulses can be excited and detected in such monolayers near their phase transition [10,11], and coexisting domains can be imaged by fluorescence microscopy. This would allow measurement of pulse-induced boundary deformation, domain translation and transient nucleation, as well as comparison of the pulse before and after it encounters a domain. Phase-separated vesicles and supported bilayers would extend such tests to bilayer membranes. Numerically and theoretically, natural extensions include three-dimensional simulations; systematic variation of viscosity, capillarity and domain size relative to the pulse width; and models that add the ingredients relevant to biological membranes, namely coupling to the aqueous environment, bending elasticity, viscoelastic surface moduli and multicomponent composition. A reduced description of the interface as an object driven by an impulse could further provide predictive scaling laws for the induced displacement.

Extending our understanding of the phenomenon would also support applications. The ability to non-destructively push and reposition a stable phase domain using longitudinal pulses offers a potential framework for memory and dynamic storage in fluid systems, which are typically considered less stable than solids. Because the domain preserves its shape and settles into a stable post-displacement equilibrium, its spatial coordinates can serve as a digital state variable. Since the translation depends on stimulus position and amplitude, sequences of pulses applied from different directions could steer domains deliberately, enabling wave-controlled switches or reconfigurable soft-matter devices.

## Supplementary Material

The Supplementary Materials provide additional information supporting this study. Section S1 details the governing equations and nondimensionalization process. Section S2 presents two supplementary figures: a trajectory of an unstable domain in phase-space and diagonal cross-sectional profiles of the domain displacement. Section S3 provides captions for the two supplementary movies.

## Acknowledgements

This work was supported by the Deutsche Forschungsgemeinschaft (DFG, German Research Foundation, grant no. SCHN 1077/10-1). MM acknowledges additional support from the Israel Science Foundation (grant no. 1297/24).

# Supplementary Materials of
# Pushing boundaries: the interaction of longitudinal pulses with coexisting phase interfaces

Sandip Das[1,#], Matthias F. Schneider[2], Mark F. Hamilton[3], and Matan Mussel[1,*]

[1] Department of Physics, Faculty of Natural Sciences, University of Haifa, Haifa 3103301, Israel
[2] Department of Physics, Technical University of Dortmund, 44227 Dortmund, Germany
[3] Applied Research Laboratories, The University of Texas at Austin, Austin, Texas 78766-9767, USA
[#] Present address: Institute of Earth Sciences, The Hebrew University of Jerusalem, Israel
* Correspondence: mmussel@univ.haifa.ac.il

The Supplementary Materials provide additional information supporting this study. Section S1 details the governing equations and nondimensionalization process. Section S2 presents two supplementary figures: a trajectory of an unstable domain in phase-space and diagonal cross-sectional profiles of the domain displacement. Section S3 provides captions for the two supplementary movies.

## S1 Dimensionless variables and parameters

In the Eulerian frame of reference, the conservation of mass, momentum and energy are, respectively,

$$\partial_t \rho + \nabla \cdot (\rho \vec{v}) = 0 \quad (S1)$$

$$\rho(\partial_t + \vec{v} \cdot \nabla)\vec{v} = \nabla \tau \quad (S2)$$

$$\rho(\partial_t + \vec{v} \cdot \nabla)E = k\nabla^2 \theta + \nabla \cdot (\tau \vec{v}) - \nabla \cdot [K\rho(\nabla \cdot \vec{v})\nabla \rho] \quad (S3)$$

Here $\tau = \tau^{NS} + \tau^{C}$ represents the stress tensor, where $\tau^{NS}$ denotes the Navier-Stokes stress tensor and $\tau^{C}$ is Korteweg’s capillarity stress tensor. Using index notation, the representation of these tensors is:

$$\tau_{ij}^{NS} = -p\delta_{ij} + \mu\left(\partial_i v_j + \partial_j v_i\right) + \lambda \partial_k v_k \delta_{ij} \quad (S4)$$

$$\tau_{ij}^{C} = K\left[\frac{1}{2}(\partial_k \rho)^2 + \rho \partial_k^2 \rho\right]\delta_{ij} - \partial_i \rho \partial_j \rho \quad (S5)$$

In addition, $k$ is the thermal conductivity and $K$ is the capillarity coefficient. The latter arises from the postulate of van der Waals that the interface has a non-zero thickness.

In equation (S4), $\mu$ and $\lambda$ are, respectively, the shear and volume coefficients of viscosity. For simplicity, we adopt Stokes' approximation, $\lambda = -\frac{2}{3}\mu$, which corresponds to a vanishing bulk viscosity, $\mu_b \equiv \lambda + \frac{2}{3}\mu = 0$, so that the viscous stress tensor is traceless and the mechanical pressure coincides with the thermodynamic pressure. We note that this is an assumption rather than a general property of fluids: real fluids generally have a positive bulk viscosity [13]. Stokes' approximation nevertheless satisfies the thermodynamic requirement $3\lambda + 2\mu \geq 0$, which guarantees non-negative viscous dissipation, and lies at its lower bound [13]. For the predominantly irrotational longitudinal pulses studied here, the viscous force depends to leading order on the combination $4\mu/3 + \zeta$ [1], so a finite bulk viscosity would mainly enhance pulse attenuation, an effect comparable to increasing the effective viscosity $\tilde{\mu}$.

The constitutive relation of the vdW equation represents the qualitative behavior of real fluids, where fluid particles possess volume and exhibit modest attractive forces

$$p = \frac{k_B \theta \rho}{m - b\rho} - \frac{a}{m^2}\rho^2 \quad (S6)$$

Here, $k_B$ is the Boltzmann constant, $m$ the mass of a fluid particle, $a$ the average attraction between particles, and $b$ the volume exclusion by a fluid particle. The final equation of the model is the specific energy constitutive relation composed of four terms: the internal energy, vdW potential energy due to the intermolecular attraction force, kinetic energy, and capillary energy, respectively,

$$E = c_v \theta - \frac{a}{m^2}\rho + \frac{v^2}{2} + \frac{K}{2}\frac{(\nabla \rho)^2}{\rho} \quad (S7)$$

with $c_v$ the specific heat capacity. The capillary energy, which might be less familiar, constitutes a density gradient-squared term that influences density gradient events, such as phase boundaries and longitudinal pulses.

The proper scales of the system are defined in Eq. 7 in terms of the critical point of the phase transition and the fluid viscosity. For convenience, we copy the equation here:

$$L = \frac{\mu}{\sqrt{\rho_c p_c}} \; ; \quad T = \frac{\mu}{p_c} \; ; \quad U = \frac{L}{T} = \sqrt{\frac{p_c}{\rho_c}}. \quad (S8)$$

The van der Waals parameters $(m, a, b)$ are related to the critical point according to:

$$\rho_c = \frac{m}{3b}, \qquad p_c = \frac{a}{27b^2}, \qquad \theta_c = \frac{8a}{27bk_B}. \quad (S9)$$

The dimensionless variables are defined by

$$\tilde{\rho} = \frac{\rho}{\rho_c}, \tilde{p} = \frac{p}{p_c}, \tilde{\theta} = \frac{\theta}{\theta_c}, \tilde{\vec{v}} = \frac{\vec{v}}{\mathrm{U}}, \tilde{E} = \frac{E}{\mathrm{U}^2}. \quad (S10)$$

The corresponding dimensionless model parameters are

$$\tilde{K} = K\frac{{\rho_c}^3}{\mu_2}, \tilde{k} = k\frac{\theta_c \rho_c}{p_c \mu}, \tilde{c}_v = c_v\frac{\theta_c \rho_c}{p_c}. \quad (S11)$$

Additionally, we introduce a dimensionless viscosity parameter, $\tilde{\mu}$, and allow it to differ from 1, as the medium viscosity is typically not constant across a phase transition.

## S2 Supporting figures

Figure S1 displays three projections ($p$-$\rho$, $\theta$-$\rho$ and $p$–$\theta$) of the local thermodynamic trajectory (dashed black line) at $(x/L, y/L) = (-0.6, -0.4)$, where the transient low-density domain nucleates following internal stimulation with $I_{ext} = 150$ (Fig. 2, Movie S2). The trajectory starts and ends on the high-density branch of the coexistence curve. After an initial compression, the rarefaction phase of the pulse lowers the density and drives the local state, almost isothermally, through the metastable and unstable regions into the stable low-density phase. Once the pressure recovers, surface tension makes the small, curved low-density domain unsustainable. The domain collapses, and the local state returns to the high-density branch.

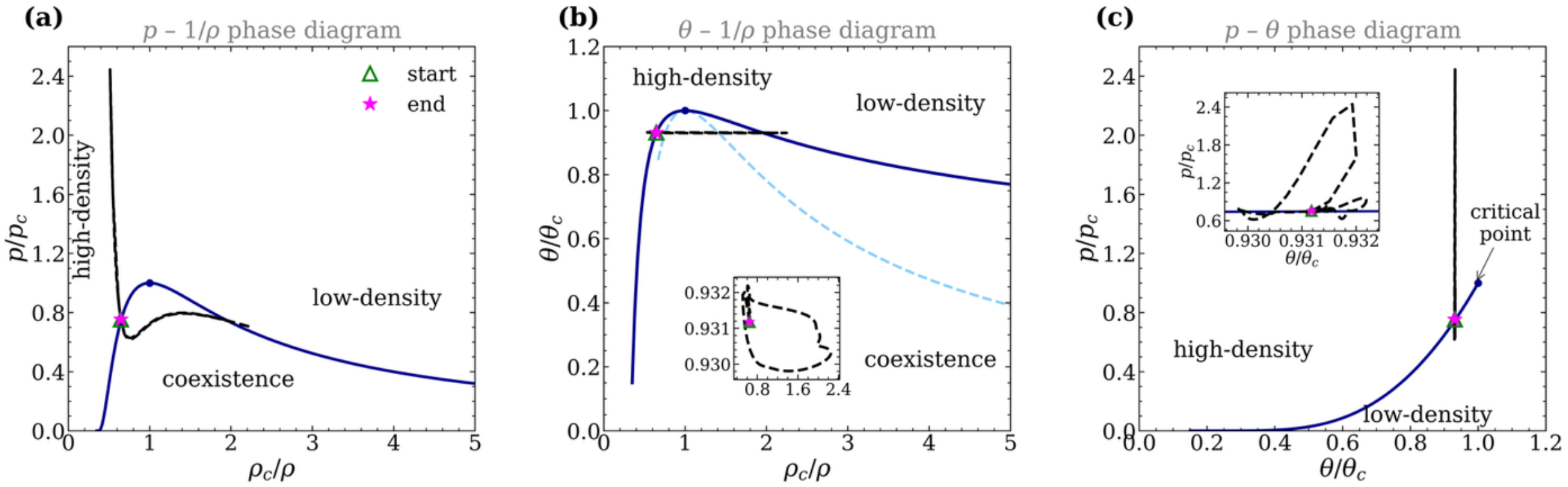

Figure S1: Local thermodynamic trajectory (dashed black line) at $(x/L, y/L) = (-0.6, -0.4)$ following internal stimulation with $I_{ext} = 150$, shown in the (a) $p$-$\rho$, (b) $\theta$-$\rho$ and (c) $p$–$\theta$ planes. Solid dark blue line: coexistence curve; dashed light blue line: spinodal curve. Triangle and star mark the initial and final states. Insets in (b) and (c) magnify the narrow temperature range.

Figure S2 displays diagonal cross-sectional profiles of the domain displacement for each scenario presented in Figure 6. The initial state profile is marked in black, demonstrating that the domain preserves its equilibrium shape but is translated further with increasing stimulus amplitude. This spatial displacement is noticeably stronger when the stimulus is applied outside the domain (Fig. S2a).

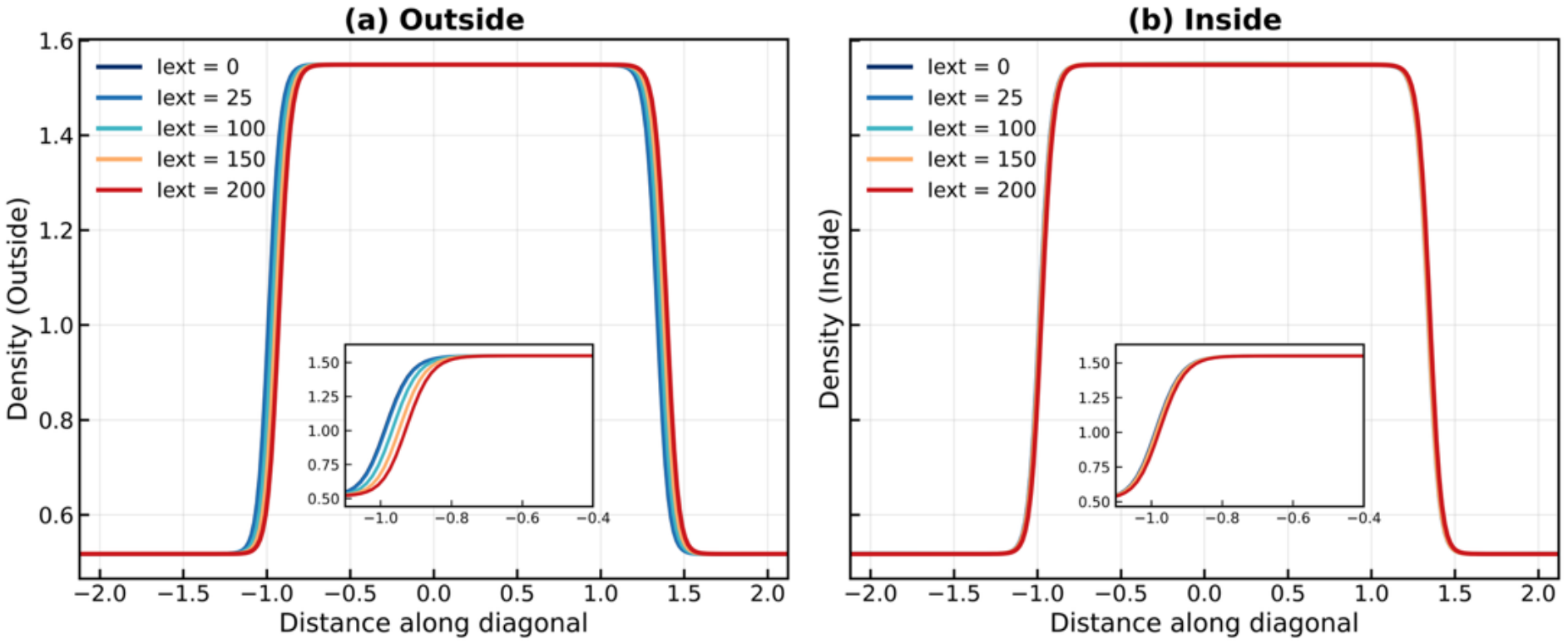

Figure S2: Diagonal displacement of the equilibrium position relative to the initial state for different excitation amplitudes. (a) Stimulus is applied outside the high-density domain, at $(x, y) = (-1.0, -0.75)$.(b) Stimulus is applied inside the high-density domain, at $(x, y) = -0.5, -0.25$.

## S3 Movies caption

Movie S1: Simulation showing a high-amplitude acoustic pulse generated in the low-density domain of a phase-separated fluid. The stimulus was initiated at coordinates$(x/L, y/L) = (-1, -0.75)$ at time $t = 0$ for a duration of $\Delta t = 0.1T$ with $I_{ext} = 150$.

Movie S2: Simulation depicting a non-linear acoustic pulse initiated in the high-density domain. The pulse induces the de novo nucleation of a low-density droplet that subsequently coalesces back into the bulk phase. The stimulus was initiated at coordinates $(x/L, y/L) = (-0.5, -0.25)$ at time $t = 0$ for a duration of $\Delta t = 0.1T$ with $I_{ext} = 150$.

<u>Movie S3:</u> Simulation showing two high-density domains in a metastable state of coexistence after an acoustic pulse has collided with them and they have relaxed back to a spherical shape. The movie shows evaporation of the smaller domain accompanied by condensation onto the larger domain. The velocity field is shown alongside. The stimulus was initiated at coordinates $(x/L, y/L) = (0,0)$.